\documentclass[10pt,aps,twocolumn,pra,superscriptaddress,nofootinbib]{revtex4-2}
\pdfoutput=1

\usepackage{amsmath, amssymb, amsthm, mathrsfs}
\usepackage[mathscr]{euscript}

\usepackage{bm, dsfont}
\usepackage[usenames,dvipsnames]{color}
\usepackage{colortbl}
\usepackage[table]{xcolor}
\usepackage{enumitem}
\usepackage{booktabs}
\usepackage{nicefrac}

\usepackage{natbib}
\usepackage[colorlinks=true,linkcolor=blue,citecolor=blue,urlcolor=blue]{hyperref}

\usepackage{hypcap}
\usepackage{verbatim, float}
\usepackage{psfrag}
\usepackage[normalem]{ulem}
\usepackage{physics}		

\usepackage{listings}
\usepackage[demo]{graphicx}

\usepackage{diagbox}	

\usepackage{relsize, scalerel}

\usepackage[caption=false]{subfig}

\usepackage[dvipsnames]{xcolor}
\definecolor{ed}{RGB}{0, 50, 200}
\definecolor{ps}{RGB}{200, 100, 0}
\definecolor{vb}{RGB}{0, 200, 0}
\definecolor{nb}{RGB}{0, 11, 200}

\newcommand{\be}{\begin{equation}}
\newcommand{\ee}{\end{equation}}

\newcommand{\id}{\mathds{1}}

\newcommand{\cE}{\mathcal {E}}

\usepackage{caption}
\usepackage{physics}

\newtheorem{theorem}{Theorem}

\newtheorem{corollary}[theorem]{Corollary}
\newtheorem{lemma}[theorem]{Lemma}

\begin{document}

\title{All Distillable States are Multi-Copy Bell Nonlocal}

\author{Victor Barizien}
\author{Nicolas Brunner}
\author{Eliot Donnadieu}
\author{Pavel Sekatski}

\affiliation{
 Department of Applied Physics, University of Geneva, Geneva, Switzerland}
 \affiliation{
 Geneva Quantum Centre, University of Geneva, Geneva, Switzerland}

\begin{abstract}
Whether all entangled states can lead to Bell inequality violation is a long-standing open question. Here we make progress in this direction, by
showing that all entangled states that are distillable exhibit multi-copy Bell nonlocality. In particular, this includes all entangled states in dimension $2 \times 2$ and $2 \times 3$. In contrast to distillation, our protocol for multi-copy Bell inequality violation uses neither classical communication nor local filtering. On the technical side, our key ingredient is the Razborov Bell test, for which we provide an efficient quantum strategy resulting in an exponential quantum vs classical gap robust to loss, which is of independent interest. 
\end{abstract}

\maketitle

\section{Introduction}

Quantum entanglement \cite{Horodecki_RMP} and Bell nonlocality \cite{Bell64} are among the quantum phenomena contrasting the most with classical physics. While the former is a property of density operators used to describe joint quantum states of two (or more) physical systems, the latter is a property of empirical data that can be observed when measuring these systems locally. Remarkably, these two properties do not always come together, and understanding their relations is a long-standing research direction \cite{Brunner14}. 

This question was first investigated in the bipartite case, starting with the discovery of entangled states admitting a local (hidden) variable model \cite{Werner89,Barrett2002}, see also \cite{Augusiak2014} Such states---commonly dubbed ``local''---cannot exhibit Bell nonlocality; for any possible local measurements performed on the two systems, the empirical data can always be perfectly reproduced by a classical model. Broad classes of local entangled states have been reported \cite{Acin2006,Hirsch2016,Cavalcanti2016,Renner2023,Zhang2023}, also in the multipartite case \cite{Augusiak2015,Bowles2016}. 

Bell nonlocality can nevertheless be activated for certain entangled states by considering more sophisticated scenarios. In particular, Bell tests with sequential measurements can reveal hidden nonlocality from certain local entangled states~\cite{Popescu1995,Gisin1996,Hirsch2013,Masanes08}. Alternatively, nonlocality can be revealed by considering network \cite{Cavalcanti11} or catalytic scenarios \cite{Bavaresco2025}. Interestingly, the gap between entanglement and nonlocality can even be closed by adding trusted/ideal quantum systems in the Bell scenario, e.g.~by using quantum inputs \cite{Buscemi12}, a network embedding with additional sources of perfect entanglement \cite{Bowles2018} or a local broadcasting process \cite{Bowles2021,sekatski2025all}. It remains however unclear whether nonlocality can be obtained from any entangled state, without resorting to additional resources that are themselves nonlocal.

One of the most natural approaches for addressing this question is the multi-copy Bell scenario, where the distant parties can perform local measurements on several copies of a given entangled state \cite{Peres96,Liang2006}. Notably, this approach keeps the original causal structure of the Bell scenario and does not require the introduction of additional elements or assumptions. Remarkably, Palazuelos has demonstrated that nonlocality can be superactivated in the multi-copy scenario \cite{Palazuelos12}. In turn, this was proven to be a generic feature of all entangled states useful for teleportation \cite{Cavalcanti13}, i.e.~featuring a high enough entanglement fraction \cite{Horodecki99}. A central open question is to determine if all entangled states can display multi-copy nonlocality. 

Here we make progress on this question, by showing that all entangled states that are distillable~\cite{Horodecki1998} are multi-copy nonlocal. In particular, this includes all entangled states in dimension $2 \times 2$ and $2 \times 3$. Importantly, while the distillation of an entangled state $\rho$ is achieved via local operations and classical communication, we demonstrate that Bell inequality violation is obtained deterministically from well-chosen local measurements on the multi-copy state $\rho^{\otimes N}$, without involving any classical communication or local filtering. On the technical side, we show that, for sufficiently large $N$, the state $\rho^{\otimes N}$ violates the so-called Razborov Bell test. In particular, we construct an efficient quantum strategy for the latter---which was originally introduced in the context of (classical) communication complexity~\cite{RAZBOROV92,Razborov_2003,Aaronson_2005,Braun15,Laplante_2018}---resulting in an exponential quantum vs classical gap. Notably, this gap is robust to loss and the Bell test requires only binary outputs and $2^{\Theta\left(N^2\right)}$ inputs per party. We conclude by pointing out two further applications of the Razborov Bell test, namely for channel activation and for reducing the threshold efficiency required to close the detection loophole. We also discuss the connection between distillability and Bell nonlocality, and point out several open questions.

\section{Problem and main result}
We consider a bipartite Bell test, where two distant observers, Alice and Bob, share an entangled $\rho$. Denote $x$ and $y$ the measurement inputs and $a$ and $b$ the corresponding outputs, the observed statistics is given by 
\begin{equation}
p(a,b|x,y) = \tr((M_{a|x}\otimes N_{b|y})\rho)
\end{equation}
where $M_{a|x}$ and $N_{b|y}$ denote the measurement operators of Alice and Bob. These satisfy $M_{a|x} \geq 0$ and $\sum_a M_{a|x}= \openone$, and similarly for $N_{b|y}$. The observed statistics admit a local model when they can be decomposed as follows: 
\begin{equation}
p(a,b|x,y) = \int d\lambda p(\lambda) p_A(a|x,\lambda) p_B(b|y,\lambda)
\end{equation}
where $\lambda$ denotes the shared classical variable, distributed according to $p(\lambda)$, while $p_A(a|x,\lambda)$ and $p_B(b|y,\lambda)$ denote Alice's and Bob's local response functions. The absence of such a local model can be witnessed by violation of a Bell inequality, implying that the statistics exhibits Bell nonlocality. 

While all pure entangled states lead to nonlocality \cite{Gisin91}, this is not the case for mixed states.  
Indeed, the statistics of certain entangled states (termed local) can be simulated exactly for any possible local measurements of Alice and Bob \cite{Werner89,Barrett2002}, hence demonstrating a separation between entanglement and Bell nonlocality in the standard (one-copy) Bell scenario. 

Astonishingly, this separation changes when multiple copies of the state can be measured jointly in each round of the Bell test. Starting from certain local entangled states $\rho$, it is possible to obtain Bell inequality violation from local measurements on $\rho^{\otimes N}$, for $N$ sufficiently large but finite \cite{Palazuelos12}. In particular, such an effect of superactivation of nonlocality is possible \cite{Cavalcanti13} for all states with fully entangled fraction above the separable threshold~\cite{Horodecki99}, i.e. 
\begin{equation}
f:= \max_{\Psi_d^{\rm ME}} \, \bra{\Psi^{\rm ME}_d} \rho \ket{\Psi^{\rm ME}_d} > \frac{1}{d},
\end{equation}
where the maximum is taken over all maximally entangled states $\ket{\Psi^{\rm ME}_d}$ of local dimension $d$. 

Here we show that any entangled state that is distillable leads to multi-copy nonlocality. Note that any state with fully entangled fraction $f>1/d$ is distillable~\cite{Horodecki99}, but the converse is not true. Hence our result significantly improves upon previous ones, and establishes a strong connection between distillability and Bell nonlocality. Formally, our main result is the following.

\begin{theorem}\label{theo: main}
Consider an entangled state $\rho$ that is distillable, i.e.~for a sufficiently large number of copies $k$ there exists a LOCC protocol $\Lambda_{\rm LOCC}$ such that 
\begin{align} \label{eq:locc_dist}
    \Tr(\Lambda_{\rm LOCC}[\rho^{\otimes k}]\, \Phi_2^+)>1/2.
\end{align}
Then there exists a finite number of copies $N$ and local measurements for Alice and Bob such that the state $\rho^{\otimes N}$ is nonlocal, i.e.~the resulting statistics violates a Bell inequality. 
\end{theorem}

\begin{corollary}\label{cor: dist gives mcnl}
    All entangled states in dimension $2 \times 2$ and $2\times 3$ are multi-copy nonlocal. This directly follows from the fact that all such states are distillable~\cite{Horodecki97}.
\end{corollary}

The proof of our main theorem works in two steps. The first step consists in constructing a Bell test with suitable properties. Specifically, we present the Razborov Bell test, whose local bound follows from Razborov's rectangle corruption lemma~\cite{RAZBOROV92}. In turn, in any local dimension $d$, we give a simple quantum strategy, which exceeds the local bound by a factor which is exponential in $d$ and is particularly robust to loss. Finally, we show that any entangled state with a sufficiently high stochastic fully entangled fraction, defined as the highest fully entangled fraction that can be extracted by local filtering, can violate the Razborov Bell inequality. We conclude by noting the required bound on the stochastic fully entangled fraction is attained by any distillable state.

\section{The Razborov Bell test}

In his initial work, Razborov derived a lower bound on the classical communication cost of deciding (with bounded error) whether two sets, presented repectively to Alice and Bob, overlap. Specifically, let $\mathcal{P}_m$ denote the subsets of $\{1,...,4m-1\}$   with $m$ elements, and let $\mu_j$ denote the uniform measure over the pairs of $m$-element subsets with a fixed overlap
\begin{align}
    M_j := \{(x,y) \in \mathcal{P}_m\times \mathcal{P}_m: |x\cap y|=j\}.
\end{align}
That is,  $\mu_j(x,y)=1/|M_j|$ if $|x\cap y|=j$, and $\mu_j(x,y)=0$ otherwise. For any two functions $A , B :\mathcal{P}_m  \to \{0,1\}$ with 
\begin{equation}
     \mathds{E}_{\mu_j}(A,B) :=\sum_{x,y\in \mathcal{P}_m} \mu_j(x,y) A(x) B(y),\\
\end{equation}
Razborov's corruption lemma~\cite{RAZBOROV92} generalizes to \cite{Braun15}
\begin{align}\label{eq: Razb lemma}
    &\mathds{E}_{\mu_1}(A,B) \geq c\,\mathds{E}_{\mu_0}(A,B)-2^{-\gamma_c(m)},\\
    &\text{where} \quad\gamma_c(m) =  \frac{(1-c)^2}{16\ln(2)}m+O(\log(m))= \Omega(m), \label{eq: Omega}
\end{align}
$c\in(0,1)$, and the asymptotic notation $\Omega(m) \geq K m$  for some $K>0$ and all $m\geq m_0$. 
For simplicity, in the rest of the paper we choose $c=1/2$. Note that the quantum communication cost of the same task has also been investigated~\cite{Razborov_2003, Aaronson_2005, Braun15}. 

The above bound can be naturally translated into a bipartite Bell test, see also~\cite{Laplante_2018}. Indeed, consider $x$ and $y$ to be Alice's and Bob's inputs, and ask them to return binary outputs $a,b \in \{0,1\}$. Let 
\begin{equation}
    p_j :=\frac{1}{|M_j|}\sum_{(x,y)\in M_j} P(1,1|x,y),
\end{equation}
be the average probability of $a=b=1$ over all inputs in $M_j$. By Eq.~\eqref{eq: Razb lemma}, any deterministic strategy (and thus by convexity any local hidden variable strategy) must satisfy
\begin{equation}\label{eq: RT}
   \frac{1}{2}\, p_0 - p_1 \,\leq\,  \mathcal{L} := 2^{-\gamma_{1/2}(m)},
\end{equation}
where the local bound $\mathcal{L}$ is not necessarily tight. This provides a linear Bell inequality, with the Bell expression given by
 \begin{align}
    & \mathcal{R}= \frac{1}{2}\, p_0 - p_1 = \sum_{x,y,a,b} \mathcal{R}_{abxy} \, P(a,b|x,y)  \\
    &\quad \text{with}\quad  \mathcal{R}_{abxy} = \delta_{ab,1}
    \begin{cases}
        -\tfrac{1}{2|M_0|} & (x,y)\in M_0 \\
        \tfrac{1}{|M_1|} & (x,y)\in M_1 \\
        0 & \text{otherwise}
    \end{cases}.
 \end{align}
 Note that this construction is not in the class of nonlocal games~\cite{BuhrmanRMP}, since the coefficients $\mathcal{R}_{abxy}$ can be negative. Indeed, the trivial local strategy which always outputs $a=b=1$ achieves the negative score $\mathcal{R}=-\frac{1}{2}$ for all $m$.

Here, we provide a simple explicit quantum strategy achieving a violation of Eq.~\eqref{eq: RT}. Namely, we consider a maximally entangled state 
\begin{equation}
    \ket{\Phi_D^+} = \frac{1}{\sqrt{D}} \sum_{i=0}^{D-1} \ket{ii}
\end{equation} in local dimension $D$ and let Alice and Bob perform the binary projective measurements $\{\mathbb{I}- \ketbra{u_x}, \ketbra{u_x}\}$ and $\{\mathbb{I}- \ketbra{v_y}, \ketbra{v_y}\}$ with
\begin{align} \label{eq:meas_strat}
    & \ket{u_x} := \frac{\ket{0} + \sum_{i\in x} \ket{i}}{\sqrt{m+1}},\quad 
     \ket{v_y} := \frac{\ket{0} - \sum_{j\in y} \ket{j}}{\sqrt{m+1}}\\
     &\text{and}\qquad |\braket{v_x}{u_x}|=\frac{1- |x\cap y|}{m+1}.
\end{align}
Note that for this strategy to be well-defined, one needs $D \geq 4m$. The probability distribution obtained by this quantum strategy verifies
\begin{equation}
\begin{split}
    P(1,1|x,y) &= \frac{|\braket{v_x}{u_x}|^2}{D},
\end{split} 
\end{equation}
as $|\braket{u_x,v_y}{\Phi_D^+}|=\tfrac{|\braket{v_x}{u_x}|}{\sqrt{D}}$. Note that $P(1,1|x,y)$ only depends on the cardinality of the overlap between the input sets $x$ and $y$, leading to $p_0= \frac{1}{{D(m+1)^2}}$ and $p_1=0$. For the Razborov test this gives a quantum score 
\begin{equation} \label{eq:Raz_score_WN}
    \mathcal{R}_{\Phi^+_D} =\frac{1}{2D(m+1)^2}.
\end{equation}
In the asymptotic limit $m\to\infty$, and setting $D=4m$, we obtain a quantum violation resulting in a ratio between quantum and classical scores
\begin{equation}\label{eq: gap}
   \frac{ \mathcal{R}_{\Phi^+_{D}}}{\mathcal{L}} \geq \frac{2^{\gamma_{1/2}\left(\frac{D}{4}\right)}}{2 D (\frac{D}{4}+1)^2} = 2^{\Omega(D
   )},
\end{equation} that is exponential in the dimension $D$. 

\section{Nonlocality activation with the Razborov test}

We now take advantage of the exponential ratio in the Razborov test when considering the multi-copy Bell scenario.  A striking consequence of the ratio in Eq.~\eqref{eq: gap} is its robustness to losses: the quantum violation persists until the transmission becomes exponentially small in $D$. This can be used to prove the following lemma.

\begin{lemma} \label{lem:filter}
    A state $\rho$ is said to have a stochastic fully entangled fraction above the separable threshold, if there exist trace non increasing CP maps $\mathcal A$ and $\mathcal B$ such that 
\begin{align}\label{eq: sFEF}
    (\mathcal{A}\otimes \mathcal{B}) [\rho] = \eta \, \tau \quad \text{with} \quad f=\bra{\Phi^+_d}\tau \ket{\Phi^+_d}>\frac{1}{d},
\end{align}
   for  $\eta>0$, some state $\tau\in L(\mathds{C}^d\otimes \mathds{C}^d)$, i.e.~$\Tr[\tau]=1$, and some $d\geq 2$. Any such $\rho$ is multi-copy nonlocal. 
\end{lemma}

Notice that allowing each party to perform a local filter can strongly enhance the fully entangled fraction of a state, at the price of introducing effective loss, namely the events rejected by the filters. Nevertheless, we now show that the quantum violation of the Razborov test can resists any amount of loss as long as the number of copies of the state is large enough.
\begin{proof}

Completing a filter $\mathcal{A}$ with the failure flag defines a channel $\Lambda_A[\,\cdot\,]=\mathcal{A}[\,\cdot\,]+(1-\Tr \mathcal{A}[\,\cdot\,]) \,\ketbra{\varnothing}{\varnothing}$. Doing this on both sides gives
\begin{align}
    \varrho = (\Lambda_A\otimes\Lambda_B)[\rho] = \eta\,\tau + (1-\eta)\,\sigma_\varnothing,
\end{align}
where the index $\varnothing$, here and below, means that at least one party carries a failure flag. 
Taking $n$ copies of this state one finds
  \begin{align}
 \varrho^{\otimes n}=  \eta^n \, \tau^{\otimes n} + (1-\eta^n) \sigma_\varnothing^{(n)},
\end{align}
where  $\bra{\Phi_D^+} \tau^{\otimes n} \ket{\Phi^+_D}=f^n$ with $D=d^n$.

 This state can be brought to the isotropic form~\cite{Horodecki1999}
\begin{equation} \label{eq:multi_copy_twirl}
    \mathcal{T}[\varrho^{\otimes n}] = \eta^n \left(f^n \Phi_D^+ + (1-f^n)\frac{\id-\Phi_D^+}{D^2-1}\right) +(1-\eta^{n}) \tilde{\sigma}_\varnothing^{(n)},
\end{equation}
by the action of the global twirling channel $\mathcal{T} : X \mapsto \int (W\otimes \bar W) X (W\otimes \bar W)^\dagger {\rm d}W$, 
where the integral is taken over the Haar measure on ${\rm SU}(D)$, $\bar W$ denotes the entry-wise complex conjugate of $W$, and both $W$ and $\bar W$ act trivially on the flag states. Note that the twirling channel is realizable with local operations and shared randomness, and therefore cannot create nonlocality, i.e.~it cannot transform a local state into a nonlocal one\footnote{Furthermore, by linearity, for the derivation below it is sufficient to apply some unitary $W\otimes \bar W$ instead  of their mixture.}.

We now consider the measurement strategy of
Eq.~\eqref{eq:meas_strat} on the state $\mathcal{T}\left[\varrho^{\otimes n}\right]$. First, we complete the measurements to output $a=0$ and $b=0$ whenever a failure flag is observed, ensuring that the contribution of $\tilde{\sigma}_\varnothing^{(n)}$ to $\mathcal{R}$ vanishes. Next, noting that $\Tr((\ketbra{u} \otimes \ketbra{v})\id) = 1$, we find
\begin{align}
    &p_0 = \eta^n \left( \frac{1}{{D(m+1)^2}}\left(f^n - \frac{1-f^n}{D^2-1}\right) + \frac{1-f^n}{D^2-1} \right), \nonumber \\
    &p_1 = \eta^n \frac{1-f^n}{D^2-1}. 
\end{align}
Hence, the Razborov score for this strategy is 
\begin{equation}
    \mathcal{R}_{\varrho^{\otimes n}} = \frac{\eta^n}{2 D (D^2-1)}\left(\frac{D^2 f^n-1}{(m+1)^2}- \frac{D^2 (1- f^n)}{D}\right)
\end{equation}
We now fix $m=n^\alpha$ with $\alpha>1$. When $D\geq 4m$, i.e.~$d^n \geq 4n^\alpha$, the quantum strategy is well-defined, and in the large $n$ limit, the score is 
\begin{align}
    \mathcal{R}_{\varrho^{\otimes n}} 
    &= \frac{\eta^n}{2d^n}\left(\frac{f^n}{n^{2\alpha}}\,\big[1+o(1)\big]
    - \frac{1}{d^n}\,\big[1+o(1)\big]\right).
\end{align}
For $f>\frac{1}{d}$, this expression further simplifies to 
\begin{equation}
    \mathcal{R}_{\varrho^{\otimes n}}  = \frac{\eta^n}{2 n^{2\alpha}}\left(\frac{f}{d}\right)^n\,\big[1+o(1)\big].
\end{equation}
The quantum score is thus positive but decreases exponentially with the number of copies $n$. Nevertheless, recall that the local bound in Eq.~\eqref{eq: RT} decreases exponentially with $m=n^\alpha$. Hence, for 
$\alpha>1$, their ratio satisfies
\begin{equation}\label{eq: score ratio}
\frac{\mathcal{R}_{\varrho^{\otimes n}} }{\mathcal{L}} \geq \frac{2^{- n \log \nicefrac{d}{\eta f}}}{2n^4\,  2^{-\gamma_{1/2}(n^\alpha)}} \big[1+o(1)\big] = 2^{\Omega(n^\alpha)}\to \infty.
\end{equation}
In the large $n$ limit, the constructed quantum strategy exhibits violation of the Razborov test for any $f>\frac{1}{d}$ and $\eta>0$, hence proving the lemma.
\end{proof}

Note that in the case where the local maps $\mathcal{A}$ and $\mathcal{B}$ are unitary, the above Lemma recovers the result that all states $\rho$ with fully entangled fraction larger than $1/d$ are multi-copy non-local~\cite{Palazuelos12, Cavalcanti13}. In these references, the nonlocality of $\rho^{\otimes n}$ is exhibited via the Khot-Vishnoi (KV) nonlocal game~\cite{Khot05}. The latter uses a number of outputs scaling as $O(d^n)$, and gives a quantum to classical ratio scaling as $2^{\Omega(n)}$. In contrast, the Razborov test uses binary outputs, and has a ratio scaling with $2^{\Omega(n^\alpha)}$ with $\alpha>1$, allowing the quantum violation to tolerate any amount of loss $\eta>0$ per copy. These advantages come from the fact that the Razborov test is not a nonlocal game\footnote{We recall that for nonlocal games, the ratio ${|\mathcal{Q}|}/{|\mathcal{L}|}$ is upper bounded by $2^{O(n)}$~\cite{palazuelos2014largest} and by the number of outputs $K$ as $O(K)$~\cite{Junge11}.}.


Finally, we observe that Theorem~\ref{theo: main} follows directly from Lemma~\ref{lem:filter}. Indeed, consider a state $\rho $ which is distillable. For a sufficiently large number of copies $k$ of $\rho$, there exist a LOCC protocol $\Lambda_{\rm LOCC}$ such that Eq.~\eqref{eq:locc_dist} holds. The bipartite channel realized by the LOCC protocol can always be written as $\Lambda_{\rm LOCC}[\bullet]= \sum_j (\mathcal{A}_j\otimes\mathcal{B}_j) [\bullet]$ with local CP maps $\mathcal{A}_j$ and $\mathcal{B}_j$. By convexity, there is at least one branch preparing a state $\eta_j \bar \rho_j := (\mathcal{A}_j\otimes\mathcal{B}_j) [\rho^{\otimes k}]$ with 
a positive probability $\eta_j>0$ and $\Tr( \bar \rho_j \Phi_2^+)>\frac{1}{2}$. This is equivalent to saying that the stochastic fully entangled fraction of $\rho^{\otimes k}$ in dimension 2 exceeds $1/2$, and implies that $\rho^{\otimes k}$ is multi-copy nonlocal by Lemma~\ref{lem:filter} for some $n\geq 1$. Thus, $\rho$ is also multi-copy non-local for $N=nk$ copies.

\section{Discussion}

Theorem 1 allows us to significantly increase the class of entangled states leading to multi-copy nonlocality and superactivation. In particular, the result covers all $2 \times 2$ and $2 \times 3$ entangled states, some of which are known to admit local models, see e.g.~\cite{Bowles2016a,Nguyen2019,Augusiak2014}.

More generally, Our work further clarifies the connection between the concepts of distillability and Bell nonlocality. While any distillable state can be first distilled by LOCC and then---once sufficiently close to an ideal Bell state---violate a Bell inequality, a stronger connection was shown by Masanes~\cite{Masanes08}, who proved that any distillable state violates the CHSH Bell inequality in the asymptotic regime of many copies with the help of local filtering. Our work shows that local filtering is in fact not necessary.

Our work has also implications on the catalytic activation of Bell nonlocality. Via the connection established in \cite{Bavaresco2025} (see also~\cite{Donnadieu26}), it implies that any distillable state leads to catalytic Bell inequality violation.

From the more technical side, the Razborov Bell test we considered has interesting properties, notably its inherent robustness to loss, which can be useful for other applications. Here we comment on two of them. First, the Razborov test is an ideal candidate Bell inequality robust to the detection loophole. In Appendix~\ref{app:detectioneff}, we show that it can tolerate arbitrarily low detection efficiencies, decreasing exponentially with the dimension $D$. This provides a small improvement on the result of Ref.~\cite{Massar2002}. Another application investigates the ability of channels to distribute nonlocal correlations. In  Appendix~\ref{app:channels}, we consider a natural class of channels (combining white noise and loss) and show that any such channel which is not entanglement-breaking can be used to distribute nonlocal correlations in the parallel scenario, which is not the case for single use of the channel \cite{sekatki23,sekatski23b}.

\section{Conclusion}

We have shown that all entangled states that are distillable lead to Bell nonlocality in the multi-copy scenario. The main open question is now whether this can be extended to all non-distillable (so-called bound-entangled~\cite{Horodecki1998}), or whether there exist some entangled states that admits a local model in the multi-copy scenario. Notably, it is known that certain bound-entangled states lead to Bell inequality violation \cite{Vertesi14} (even in the single-copy regime), while others admit a local model \cite{Hirsch2016,Tendick2020}. Answering this question will likely require novel techniques beyond the Razborov Bell test. 

These questions are also relevant in the multipartite case, where different notions of entanglement and nonlocality can be considered, see e.g.~\cite{Bancal2013,Augusiak2006,Vertesi2012}. For the strongest notion of genuine multipartite nonlocality, it was recently shown that multi-copy activation was possible \cite{Contreras2022}, even starting from states with minimal entanglement depth \cite{Miethlinger2026}. Whether this can be generalized to all entangled states that are not partition separable is interesting.

\section{Disclosure on the use of AI}
The main results have been obtained via interactive discussions with OpenAI's GPT Astra 6.2. The verification and simplification of the results, and writing of the manuscript were done by the authors, who take full responsibility for the content of the manuscript.

\section{Acknowledgments}
 We acknowledge funding by the Swiss National Science Foundations (projects 219366 and 236580). This work was funded with a grant from the Foundation for the University of Geneva.

\bibliography{biblio}

@article{Horodecki_RMP,
  title = {Quantum entanglement},
  author = {Horodecki, Ryszard and Horodecki, Pawe{\l{}} and Horodecki, Micha{\l{}} and Horodecki, Karol},
  journal = {Rev. Mod. Phys.},
  volume = {81},
  issue = {2},
  pages = {865--942},
  numpages = {0},
  year = {2009},
  month = {Jun},
  publisher = {American Physical Society},
  doi = {10.1103/RevModPhys.81.865},
  url = {https://link.aps.org/doi/10.1103/RevModPhys.81.865}
}

@article{Augusiak2006,
  title = {Bound entanglement maximally violating Bell inequalities: Quantum entanglement is not fully equivalent to cryptographic security},
  author = {Augusiak, Remigiusz and Horodecki, Pawel},
  journal = {Phys. Rev. A},
  volume = {74},
  issue = {1},
  pages = {010305(R)},
  numpages = {4},
  year = {2006},
  month = {Jul},
  publisher = {American Physical Society},
  doi = {10.1103/PhysRevA.74.010305},
  url = {https://link.aps.org/doi/10.1103/PhysRevA.74.010305}
}

@article{Vertesi2012,
  title = {Quantum Nonlocality Does Not Imply Entanglement Distillability},
  author = {V{\'e}rtesi, Tam{\'a}s and Brunner, Nicolas},
  journal = {Phys. Rev. Lett.},
  volume = {108},
  issue = {3},
  pages = {030403},
  numpages = {4},
  year = {2012},
  month = {Jan},
  publisher = {American Physical Society},
  doi = {10.1103/PhysRevLett.108.030403},
  url = {https://link.aps.org/doi/10.1103/PhysRevLett.108.030403}
}

@article{Bancal2013,
  title = {Definitions of multipartite nonlocality},
  author = {Bancal, Jean-Daniel and Barrett, Jonathan and Gisin, Nicolas and Pironio, Stefano},
  journal = {Phys. Rev. A},
  volume = {88},
  issue = {1},
  pages = {014102},
  numpages = {5},
  year = {2013},
  month = {Jul},
  publisher = {American Physical Society},
  doi = {10.1103/PhysRevA.88.014102},
  url = {https://link.aps.org/doi/10.1103/PhysRevA.88.014102}
}

@article{Nguyen2019,
  title = {Geometry of Einstein-Podolsky-Rosen Correlations},
  author = {Nguyen, H. Chau and Nguyen, Huy-Viet and G{\"u}hne, Otfried},
  journal = {Phys. Rev. Lett.},
  volume = {122},
  issue = {24},
  pages = {240401},
  numpages = {6},
  year = {2019},
  month = {Jun},
  publisher = {American Physical Society},
  doi = {10.1103/PhysRevLett.122.240401},
  url = {https://link.aps.org/doi/10.1103/PhysRevLett.122.240401}
}

@article{Bowles2016a,
  title = {Sufficient criterion for guaranteeing that a two-qubit state is unsteerable},
  author = {Bowles, Joseph and Hirsch, Flavien and Quintino, Marco T{\'u}lio and Brunner, Nicolas},
  journal = {Phys. Rev. A},
  volume = {93},
  issue = {2},
  pages = {022121},
  numpages = {7},
  year = {2016},
  month = {Feb},
  publisher = {American Physical Society},
  doi = {10.1103/PhysRevA.93.022121},
  url = {https://link.aps.org/doi/10.1103/PhysRevA.93.022121}
}

@article{Augusiak2014,
   title={Local hidden–variable models for entangled quantum states},
   volume={47},
   ISSN={1751-8121},
   url={http://dx.doi.org/10.1088/1751-8113/47/42/424002},
   DOI={10.1088/1751-8113/47/42/424002},
   number={42},
   journal={Journal of Physics A: Mathematical and Theoretical},
   publisher={IOP Publishing},
   author={Augusiak, R and Demianowicz, M and Acín, A},
   year={2014},
   month=Oct, pages={424002} }

@article{Aaronson_2005,
  author  = {Aaronson, Scott and Ambainis, Andris},
  title   = {Quantum Search of Spatial Regions},
  journal = {Theory of Computing},
  volume  = {1},
  number  = {4},
  pages   = {47--79},
  year    = {2005},
  doi     = {10.4086/toc.2005.v001a004},
  eprint  = {quant-ph/0303041}
}

@article{BuhrmanRMP,
  title = {Nonlocality and communication complexity},
  author = {Buhrman, Harry and Cleve, Richard and Massar, Serge and de Wolf, Ronald},
  journal = {Rev. Mod. Phys.},
  volume = {82},
  issue = {1},
  pages = {665--698},
  numpages = {0},
  year = {2010},
  month = {Mar},
  publisher = {American Physical Society},
  doi = {10.1103/RevModPhys.82.665},
  url = {https://link.aps.org/doi/10.1103/RevModPhys.82.665}
}

@article{Bavaresco2025,
  title = {Catalytic Activation of Bell Nonlocality},
  author = {Bavaresco, Jessica and Brunner, Nicolas and Girardin, Antoine and Lipka-Bartosik, Patryk and Sekatski, Pavel},
  journal = {Phys. Rev. Lett.},
  volume = {135},
  issue = {22},
  pages = {220203},
  numpages = {8},
  year = {2025},
  month = {Nov},
  publisher = {American Physical Society},
  doi = {10.1103/5dth-7zm8},
  url = {https://link.aps.org/doi/10.1103/5dth-7zm8}
}

@misc{Miethlinger2026,
      title={Superactivation of genuine multipartite Bell nonlocality from two-party entanglement}, 
      author={Markus Miethlinger and Riccardo Castellano and Pavel Sekatski and Nicolas Brunner},
      year={2026},
      eprint={2603.17783},
      archivePrefix={arXiv},
      primaryClass={quant-ph},
      url={https://arxiv.org/abs/2603.17783}, 
}

@article{Contreras2022,
  title = {Asymptotic Survival of Genuine Multipartite Entanglement in Noisy Quantum Networks Depends on the Topology},
  author = {Contreras-Tejada, Patricia and Palazuelos, Carlos and de Vicente, Julio I.},
  journal = {Phys. Rev. Lett.},
  volume = {128},
  issue = {22},
  pages = {220501},
  numpages = {6},
  year = {2022},
  month = {May},
  publisher = {American Physical Society},
  doi = {10.1103/PhysRevLett.128.220501},
  url = {https://link.aps.org/doi/10.1103/PhysRevLett.128.220501}
}

@article{Horodecki1998,
  title = {Mixed-State Entanglement and Distillation: Is there a ``Bound'' Entanglement in Nature?},
  author = {Horodecki, Micha{\l{}} and Horodecki, Pawe{\l{}} and Horodecki, Ryszard},
  journal = {Phys. Rev. Lett.},
  volume = {80},
  issue = {24},
  pages = {5239--5242},
  numpages = {0},
  year = {1998},
  month = {Jun},
  publisher = {American Physical Society},
  doi = {10.1103/PhysRevLett.80.5239},
  url = {https://link.aps.org/doi/10.1103/PhysRevLett.80.5239}
}

@article{Tendick2020,
   title={Activation of Nonlocality in Bound Entanglement},
   volume={124},
   ISSN={1079-7114},
   url={http://dx.doi.org/10.1103/PhysRevLett.124.050401},
   DOI={10.1103/physrevlett.124.050401},
   number={5},
   journal={Physical Review Letters},
   publisher={American Physical Society (APS)},
   author={Tendick, Lucas and Kampermann, Hermann and Bruß, Dagmar},
   year={2020},
   month=Feb }

@article{Liang2006,
   title={Better Bell-inequality violation by collective measurements},
   volume={73},
   ISSN={1094-1622},
   url={http://dx.doi.org/10.1103/PhysRevA.73.052116},
   DOI={10.1103/physreva.73.052116},
   number={5},
   journal={Physical Review A},
   publisher={American Physical Society (APS)},
   author={Liang, Yeong-Cherng and Doherty, Andrew C.},
   year={2006},
   month=May }

@article{Bowles2021,
   title={Single-copy activation of Bell nonlocality via broadcasting of quantum states},
   volume={5},
   ISSN={2521-327X},
   url={http://dx.doi.org/10.22331/q-2021-07-13-499},
   DOI={10.22331/q-2021-07-13-499},
   journal={Quantum},
   publisher={Verein zur Forderung des Open Access Publizierens in den Quantenwissenschaften},
   author={Bowles, Joseph and Hirsch, Flavien and Cavalcanti, Daniel},
   year={2021},
   month=Jul, pages={499} }

@article{Bowles2016,
  title = {Genuinely Multipartite Entangled Quantum States with Fully Local Hidden Variable Models and Hidden Multipartite Nonlocality},
  author = {Bowles, Joseph and Francfort, J{\'e}r{\'e}mie and Fillettaz, Mathieu and Hirsch, Flavien and Brunner, Nicolas},
  journal = {Phys. Rev. Lett.},
  volume = {116},
  issue = {13},
  pages = {130401},
  numpages = {5},
  year = {2016},
  month = {Mar},
  publisher = {American Physical Society},
  doi = {10.1103/PhysRevLett.116.130401},
  url = {https://link.aps.org/doi/10.1103/PhysRevLett.116.130401}
}

@article{Augusiak2015,
  title = {Entanglement and Nonlocality are Inequivalent for Any Number of Parties},
  author = {Augusiak, R. and Demianowicz, M. and Tura, J. and Ac{\'{\i}}n, A.},
  journal = {Phys. Rev. Lett.},
  volume = {115},
  issue = {3},
  pages = {030404},
  numpages = {5},
  year = {2015},
  month = {Jul},
  publisher = {American Physical Society},
  doi = {10.1103/PhysRevLett.115.030404},
  url = {https://link.aps.org/doi/10.1103/PhysRevLett.115.030404}
}

@article{Acin2006,
   title={Grothendieck’s constant and local models for noisy entangled quantum states},
   volume={73},
   ISSN={1094-1622},
   url={http://dx.doi.org/10.1103/PhysRevA.73.062105},
   DOI={10.1103/physreva.73.062105},
   number={6},
   journal={Physical Review A},
   publisher={American Physical Society (APS)},
   author={Acín, Antonio and Gisin, Nicolas and Toner, Benjamin},
   year={2006},
   month=Jun }

@article{Cavalcanti2016,
  title = {General Method for Constructing Local Hidden Variable Models for Entangled Quantum States},
  author = {Cavalcanti, D. and Guerini, L. and Rabelo, R. and Skrzypczyk, P.},
  journal = {Phys. Rev. Lett.},
  volume = {117},
  issue = {19},
  pages = {190401},
  numpages = {6},
  year = {2016},
  month = {Nov},
  publisher = {American Physical Society},
  doi = {10.1103/PhysRevLett.117.190401},
  url = {https://link.aps.org/doi/10.1103/PhysRevLett.117.190401}
}

@article{Hirsch2016,
   title={Algorithmic Construction of Local Hidden Variable Models for Entangled Quantum States},
   volume={117},
   ISSN={1079-7114},
   url={http://dx.doi.org/10.1103/PhysRevLett.117.190402},
   DOI={10.1103/physrevlett.117.190402},
   number={19},
   journal={Physical Review Letters},
   publisher={American Physical Society (APS)},
   author={Hirsch, Flavien and Quintino, Marco Túlio and Vértesi, Tamás and Pusey, Matthew F. and Brunner, Nicolas},
   year={2016},
   month=Nov }

@article{Horodecki1999,
  author  = {Horodecki, Micha{\l} and Horodecki, Pawe{\l}},
  title   = {Reduction criterion of separability and limits for a class of distillation protocols},
  journal = {Phys. Rev. A},
  volume  = {59},
  pages   = {4206--4216},
  year    = {1999},
  doi     = {10.1103/PhysRevA.59.4206}
}

@article{Werner89,
  title   = {Quantum states with Einstein-Podolsky-Rosen correlations admitting a hidden-variable model},
  author  = {Werner, Reinhard F.},
  journal = {Phys. Rev. A},
  volume  = {40},
  pages   = {4277--4281},
  year    = {1989},
  doi     = {10.1103/PhysRevA.40.4277}
}

@article{Barrett2002,
  title = {Nonsequential positive-operator-valued measurements on entangled mixed states do not always violate a Bell inequality},
  author = {Barrett, Jonathan},
  journal = {Phys. Rev. A},
  volume = {65},
  issue = {4},
  pages = {042302},
  numpages = {4},
  year = {2002},
  month = {Mar},
  publisher = {American Physical Society},
  doi = {10.1103/PhysRevA.65.042302},
  url = {https://link.aps.org/doi/10.1103/PhysRevA.65.042302}
}

@article{Zhang2023,
  title = {Exact Steering Bound for Two-Qubit Werner States},
  author = {Zhang, Yujie and Chitambar, Eric},
  journal = {Phys. Rev. Lett.},
  volume = {132},
  issue = {25},
  pages = {250201},
  numpages = {7},
  year = {2024},
  month = {Jun},
  publisher = {American Physical Society},
  doi = {10.1103/PhysRevLett.132.250201},
  url = {https://link.aps.org/doi/10.1103/PhysRevLett.132.250201}
}

@article{Renner2023,
  title = {Compatibility of Generalized Noisy Qubit Measurements},
  author = {Renner, Martin J.},
  journal = {Phys. Rev. Lett.},
  volume = {132},
  issue = {25},
  pages = {250202},
  numpages = {8},
  year = {2024},
  month = {Jun},
  publisher = {American Physical Society},
  doi = {10.1103/PhysRevLett.132.250202},
  url = {https://link.aps.org/doi/10.1103/PhysRevLett.132.250202}
}

@article{Bowles2018,
  author  = {Bowles, Joseph and {\v{S}}upi{\'c}, Ivan and Cavalcanti, Daniel and Ac{\'i}n, Antonio},
  title   = {Device-Independent Entanglement Certification of All Entangled States},
  journal = {Phys. Rev. Lett.},
  volume  = {121},
  pages   = {180503},
  year    = {2018},
  doi     = {10.1103/PhysRevLett.121.180503}
}

@article{sekatski2025all,
  title={All Entangled States are Nonlocal and Self-Testable in the Broadcast Scenario},
  author={Sekatski, Pavel and Pauwels, Jef},
  journal={arXiv preprint arXiv:2512.15656},
  year={2025}
}

@article{Bell64,
  title = {On the Einstein Podolsky Rosen paradox},
  author = {Bell, J. S.},
  journal = {Physics Physique Fizika},
  volume = {1},
  issue = {3},
  pages = {195--200},
  numpages = {6},
  year = {1964},
  month = {Nov},
  publisher = {American Physical Society},
  doi = {10.1103/PhysicsPhysiqueFizika.1.195},
  url = {https://link.aps.org/doi/10.1103/PhysicsPhysiqueFizika.1.195}
}

@article{Massar2002,
  author        = {Massar, Serge},
  title         = {Nonlocality, closing the detection loophole, and communication complexity},
  journal       = {Phys. Rev. A},
  volume        = {65},
  pages         = {032121},
  year          = {2002},
  doi           = {10.1103/PhysRevA.65.032121},
  eprint        = {quant-ph/0109008},
  archivePrefix = {arXiv}
}

@article{palazuelos2014largest,
  title={On the largest Bell violation attainable by a quantum state},
  author={Palazuelos, Carlos},
  journal={Journal of Functional Analysis},
  volume={267},
  number={7},
  pages={1959--1985},
  year={2014},
  publisher={Elsevier}
}

@article{sekatski23b,
  title = {Compatibility of projective measurements subject to white noise and loss},
  author = {Sekatski, Pavel},
  journal = {Phys. Rev. A},
  volume = {109},
  issue = {2},
  pages = {022215},
  numpages = {8},
  year = {2024},
  month = {Feb},
  publisher = {American Physical Society},
  doi = {10.1103/PhysRevA.109.022215},
  url = {https://link.aps.org/doi/10.1103/PhysRevA.109.022215}
}

@article{Razborov_2003,
   title={Quantum communication complexity of symmetric predicates},
   volume={67},
   ISSN={1468-4810},
   url={http://dx.doi.org/10.1070/IM2003v067n01ABEH000422},
   DOI={10.1070/im2003v067n01abeh000422},
   number={1},
   journal={Izvestiya: Mathematics},
   publisher={Steklov Mathematical Institute},
   author={Razborov, A A},
   year={2003},
   month=Feb, pages={145–159} }

@article{Laplante_2018,
   title={Robust Bell inequalities from communication complexity},
   volume={2},
   ISSN={2521-327X},
   url={http://dx.doi.org/10.22331/q-2018-06-07-72},
   DOI={10.22331/q-2018-06-07-72},
   journal={Quantum},
   publisher={Verein zur Forderung des Open Access Publizierens in den Quantenwissenschaften},
   author={Laplante, Sophie and Laurière, Mathieu and Nolin, Alexandre and Roland, Jérémie and Senno, Gabriel},
   year={2018},
   month=Jun, pages={72} }

@article{sekatki23,
  title = {Unlimited One-Way Steering},
  author = {Sekatski, Pavel and Giraud, Florian and Uola, Roope and Brunner, Nicolas},
  journal = {Phys. Rev. Lett.},
  volume = {131},
  issue = {11},
  pages = {110201},
  numpages = {5},
  year = {2023},
  month = {Sep},
  publisher = {American Physical Society},
  doi = {10.1103/PhysRevLett.131.110201},
  url = {https://link.aps.org/doi/10.1103/PhysRevLett.131.110201}
}

@article{Masanes08,
  title = {All Bipartite Entangled States Display Some Hidden Nonlocality},
  author = {Masanes, Llu{\'{\i}}s and Liang, Yeong-Cherng and Doherty, Andrew C.},
  journal = {Phys. Rev. Lett.},
  volume = {100},
  issue = {9},
  pages = {090403},
  numpages = {4},
  year = {2008},
  month = {Mar},
  publisher = {American Physical Society},
  doi = {10.1103/PhysRevLett.100.090403},
  url = {https://link.aps.org/doi/10.1103/PhysRevLett.100.090403}
}

@article{Vertesi14,
   title={Disproving the Peres conjecture by showing Bell nonlocality from bound entanglement},
   volume={5},
   ISSN={2041-1723},
   url={http://dx.doi.org/10.1038/ncomms6297},
   DOI={10.1038/ncomms6297},
   number={1},
   journal={Nature Communications},
   publisher={Springer Science and Business Media LLC},
   author={Vértesi, Tamás and Brunner, Nicolas},
   year={2014},
   month=Nov }

@misc{Donnadieu26,
      title={Catalytic Activation of Genuine Multipartite Entanglement and Nonlocality}, 
      author={Eliot Donnadieu and Pavel Sekatski and Nicolas Brunner and Victor Barizien},
      year={2026},
      eprint={2609.18570},
      archivePrefix={arXiv},
      primaryClass={quant-ph},
      url={https://arxiv.org/abs/2609.18570}, 
}

@article{Buscemi12,
   title={All Entangled Quantum States Are Nonlocal},
   volume={108},
   ISSN={1079-7114},
   url={http://dx.doi.org/10.1103/PhysRevLett.108.200401},
   DOI={10.1103/physrevlett.108.200401},
   number={20},
   journal={Physical Review Letters},
   publisher={American Physical Society (APS)},
   author={Buscemi, Francesco},
   year={2012},
   month=May }

@article{Palazuelos12,
   title={Superactivation of Quantum Nonlocality},
   volume={109},
   ISSN={1079-7114},
   url={http://dx.doi.org/10.1103/PhysRevLett.109.190401},
   DOI={10.1103/physrevlett.109.190401},
   number={19},
   journal={Physical Review Letters},
   publisher={American Physical Society (APS)},
   author={Palazuelos, Carlos},
   year={2012},
   month=Nov }

@article{Cavalcanti13,
   title={All quantum states useful for teleportation are nonlocal resources},
   volume={87},
   ISSN={1094-1622},
   url={http://dx.doi.org/10.1103/PhysRevA.87.042104},
   DOI={10.1103/physreva.87.042104},
   number={4},
   journal={Physical Review A},
   publisher={American Physical Society (APS)},
   author={Cavalcanti, Daniel and Acín, Antonio and Brunner, Nicolas and Vértesi, Tamás},
   year={2013},
   month=Apr }

@article{Peres96,
   title={Collective tests for quantum nonlocality},
   volume={54},
   ISSN={1094-1622},
   url={http://dx.doi.org/10.1103/PhysRevA.54.2685},
   DOI={10.1103/physreva.54.2685},
   number={4},
   journal={Physical Review A},
   publisher={American Physical Society (APS)},
   author={Peres, Asher},
   year={1996},
   month=Oct, pages={2685–2689} }

@article{Khot05,
  title={The unique games conjecture, integrality gap for cut problems and embeddability of negative type metrics into l/sub 1/},
  author={Subhash Khot and Nisheeth K. Vishnoi},
  journal={46th Annual IEEE Symposium on Foundations of Computer Science (FOCS'05)},
  year={2005},
  pages={53-62},
  url={https://api.semanticscholar.org/CorpusID:6914002}
}

@article{Popescu1995,
  author  = {Popescu, Sandu},
  title   = {Bell's Inequalities and Density Matrices: Revealing ``Hidden'' Nonlocality},
  journal = {Phys. Rev. Lett.},
  volume  = {74},
  pages   = {2619--2622},
  year    = {1995},
  doi     = {10.1103/PhysRevLett.74.2619}
}

@article{Gisin1996,
  author  = {Gisin, N.},
  title   = {Hidden quantum nonlocality revealed by local filters},
  journal = {Phys. Lett. A},
  volume  = {210},
  pages   = {151--156},
  year    = {1996},
  doi     = {10.1016/S0375-9601(96)80001-6}
}

@article{Hirsch2013,
  author  = {Hirsch, Flavien and Quintino, Marco T{\'u}lio and Bowles, Joseph and Brunner, Nicolas},
  title   = {Genuine Hidden Quantum Nonlocality},
  journal = {Phys. Rev. Lett.},
  volume  = {111},
  pages   = {160402},
  year    = {2013},
  doi     = {10.1103/PhysRevLett.111.160402}
}

@article{Braun15,
  title={Approximation limits of linear programs (beyond hierarchies)},
  author={Braun, G{\'a}bor and Fiorini, Samuel and Pokutta, Sebastian and Steurer, David},
  journal={Mathematics of Operations Research},
  volume={40},
  number={3},
  pages={756--772},
  year={2015},
  publisher={INFORMS}
}

@article{Gisin91,
title = {Bell's inequality holds for all non-product states},
journal = {Physics Letters A},
volume = {154},
number = {5},
pages = {201-202},
year = {1991},
issn = {0375-9601},
doi = {https://doi.org/10.1016/0375-9601(91)90805-I},
url = {https://www.sciencedirect.com/science/article/pii/037596019190805I},
author = {N. Gisin}
}

@article{Cavalcanti11,
  title = {Quantum networks reveal quantum nonlocality},
  author = {Cavalcanti, D. and Almeida, M. L. and Scarani, V. and Ac\'in, A.},
  journal = {Nat. Commun.},
  volume = {2},
  pages = {184},
  year = {2011},
  doi = {10.1038/ncomms1193}
}

@article{RAZBOROV92,
title = {On the distributional complexity of disjointness},
journal = {Theoretical Computer Science},
volume = {106},
number = {2},
pages = {385-390},
year = {1992},
issn = {0304-3975},
doi = {https://doi.org/10.1016/0304-3975(92)90260-M},
url = {https://www.sciencedirect.com/science/article/pii/030439759290260M},
author = {A.A. Razborov}
}

@article{Junge11,
   title={Large Violation of Bell Inequalities with Low Entanglement},
   volume={306},
   ISSN={1432-0916},
   url={http://dx.doi.org/10.1007/s00220-011-1296-8},
   DOI={10.1007/s00220-011-1296-8},
   number={3},
   journal={Communications in Mathematical Physics},
   publisher={Springer Science and Business Media LLC},
   author={Junge, M. and Palazuelos, C.},
   year={2011},
   month=Jul, pages={695–746} }

@article{Horodecki97,
  title = {Inseparable Two Spin- $\frac{1}{2}$ Density Matrices Can Be Distilled to a Singlet Form},
  author = {Horodecki, Micha{\l{}} and Horodecki, Pawe{\l{}} and Horodecki, Ryszard},
  journal = {Phys. Rev. Lett.},
  volume = {78},
  issue = {4},
  pages = {574--577},
  numpages = {0},
  year = {1997},
  month = {Jan},
  publisher = {American Physical Society},
  doi = {10.1103/PhysRevLett.78.574},
  url = {https://link.aps.org/doi/10.1103/PhysRevLett.78.574}
}

@article{Horodecki99,
  title = {Reduction criterion of separability and limits for a class of distillation protocols},
  author = {Horodecki, Micha{\l{}} and Horodecki, Pawe{\l{}}},
  journal = {Phys. Rev. A},
  volume = {59},
  issue = {6},
  pages = {4206--4216},
  numpages = {0},
  year = {1999},
  month = {Jun},
  publisher = {American Physical Society},
  doi = {10.1103/PhysRevA.59.4206},
  url = {https://link.aps.org/doi/10.1103/PhysRevA.59.4206}
}

@article{Brunner14,
  title = {Bell nonlocality},
  author = {Brunner, Nicolas and Cavalcanti, Daniel and Pironio, Stefano and Scarani, Valerio and Wehner, Stephanie},
  journal = {Rev. Mod. Phys.},
  volume = {86},
  issue = {2},
  pages = {419--478},
  numpages = {60},
  year = {2014},
  month = {Apr},
  publisher = {American Physical Society},
  doi = {10.1103/RevModPhys.86.419},
  url = {https://link.aps.org/doi/10.1103/RevModPhys.86.419}
}

\appendix

\vspace{10pt}

\section{Nonlocality with arbitrary detection efficiency} \label{app:detectioneff}

The Razborov test is also a natural tool to exhibit nonlocality with arbitrary low detection efficiency. Indeed, consider its score for a quantum model with the state $\Phi_D^+$ in dimension $D=4m$ and detectors with total efficiency $\eta=\eta_A \eta_B$. By Eq.~\eqref{eq:Raz_score_WN} one finds
\begin{align}
\mathcal{R}_{\Phi_D^+, \eta} = \frac{\eta}{8 m(m+1)^2}. 
\end{align}
To display nonlocality it must exceed the local upper bound $\mathcal{L}= 2^{-\Omega(m)}$. With the explicit expression of Eq.~\eqref{eq: Omega} for $c=1/2$, we find that in the low transmission limit this condition reads
\begin{equation}
    \eta > 2^{-\Omega(D)} \quad \text{with} \quad \Omega(D) = \frac{D}{2^8 \ln(2)}+ O(\log(D)) 
\end{equation}
In other words, to display nonlocality it is sufficient to take entangled systems of dimension $D$, increasing logarithmically with the inverse efficiency $1/\eta$. This reproduces the result of Massar~\cite{Massar2002}, who showed an exponential scaling of the critical detection efficiency with the dimension. The prefactor of the Razborov test is even slightly better, with $\frac{1}{2^8 \ln(2)}\approx 0.0056$ versus $0.0035$ reported in Ref.~\cite{Massar2002}. This value can be further increased up to a factor $4$ by using a larger constant $c<1$ in the definition of the Bell test, as summarized below.

\begin{corollary}\label{cor: efficiency}
There is a nonlocal quantum strategy with a bipartite state in local dimension $D$ and measurements with total detection efficiency $\eta=\eta_A \eta_B$ if
\begin{align}
    \eta > 2^{-\alpha D +O(\log(D))}
\end{align}
with $\alpha$ arbitrary close to $ \frac{1}{64 \ln(2)}\approx 0.022542$.
\end{corollary}

\section{Distributing nonlocality though imperfect channels.} \label{app:channels}

In quantum communication with discrete variables, the transmission of quantum information is affected by two types of imperfection of a different nature: noise and loss. The former transforms the system's state inside the Hilbert space where the information is encoded. The latter maps it outside of this space, typically to the vacuum state $\ket{\varnothing}$.  For a $d$-dimensional quantum system, the natural way to capture both effects at the same time is to consider a combination of white noise and loss, given by the following channel family
\begin{align}
    \cE^{(\eta,v)}[X]= &\eta v\,  X + \eta (1-v)\tr[X]\,\frac{\id}{d} \nonumber \\ 
    &+ (1-\eta) \tr[X] \, \ketbra{\varnothing}.
\end{align}
A channel $\mathcal{E}^{(\eta,v)}$ is entanglement preserving (not entanglement breaking) if and only if~\cite{Horodecki99}
\begin{equation}\label{eq: EP}
 v > \frac{1}{d+1} 
\end{equation}

On the other hand, a single copy of an entanglement preserving channel $\mathcal{E}^{(\eta,v)}$ cannot always be used to distribute nonlocal correlations. For instance, $\cE^{(\eta,v)}$ is known to be incompatibility breaking~\cite{sekatki23} if
\begin{align}
    \eta \leq (1-v)^{d-1};
\end{align}
while necessary and sufficient conditions for $\cE^{(\eta,v)}$ being incompatibility breaking for PVMs can be found in Ref.~\cite{sekatski23b}. An incompatibility breaking channel can not be used to distribute a state which exhibits nonlocality. For a single channel use there is thus a gap between the capacity of the channel to distribute entanglement and its capacity to distribute nonlocal correlations.

The following corollary shows that for the family  $\mathcal{E}^{(\eta,v)}$ this gap disappears, when allowing for multiple (parallels) uses of the channel.

\begin{corollary}\label{cor: channel_NL}
   The channel $\mathcal{E}^{(\eta,v)}$ is multi-copy nonlocality preserving iff $\mathcal{E}^{(\eta,v)}$ is entanglement preserving. 
\end{corollary}
\begin{proof}
    Sending one of the two systems prepared in a maximally entangled state $\Phi^+_d$ through the channel $\mathcal{E}^{(\eta,v)}$ distributes its Choi state 
    \begin{align}\label{eq: Choi}
        \left({\rm id}\otimes \mathcal{E}^{(\eta,v)}\right) [\Phi_d^+]&=\eta \left(v \, \Phi_d^+ + (1-v)\frac{\id}{d^2}\right)\nonumber \\
      &+ (1-\eta) \frac{\id}{d}\otimes \ketbra{\varnothing}
   \end{align}between Alice and Bob.  This state has a stochastic fully entangled fraction $f=v+\frac{1-v}{d^2}$. By Lemma~\ref{lem:filter} it is multi-copy nonlocal for $f>\frac{1}{d}$ or $ v > \frac{1}{d+1} 
$, which is also the condition in Eq.~\eqref{eq: EP} for the channel $\mathcal{E}^{(\eta,v)}$ being entanglement preserving.
\end{proof}

\end{document}